\documentclass[reprint,aps,prx,superscriptaddress,nofootinbib,longbibliography]{revtex4-2}

\usepackage{amsmath}
\usepackage{amssymb}
\usepackage{bm}
\usepackage{graphicx}
\usepackage{xcolor}
\usepackage[colorlinks=true,linkcolor=blue,citecolor=blue,urlcolor=blue]{hyperref}
\usepackage{changes}

\newcommand{\Oh}{\Omega_0}          % intrinsic torsion
\newcommand{\Wc}{W_{\rm c}}               % crossover width
\newcommand{\free}{f}

\begin{document}

\title{Chirality and Diameter Selection in Peptide Nanotubes Arising from Microscopic Lattice Shear}

\author{Li Deng}
\email{dengli@uhrs.edu.cn}
\affiliation{School of Life Sciences and Health, University of Health and Rehabilitation Sciences, 369 Dengyun Road, Qingdao 266071, China}

\author{Yanting Wang}
\email{wangyt@itp.ac.cn}
\affiliation{Institute of Theoretical Physics, Chinese Academy of Sciences, 55 East Zhongguancun Road, Beijing 100190, China}
\affiliation{School of Physical Sciences, University of Chinese Academy of Sciences, 19 Yuquan Road, Beijing 100049, China}

\date{\today}

\begin{abstract}
Chiral peptide assemblies evolve from narrow twisted ribbons through wider helical ribbons into closed nanotubes, while the molecular origin of the width-dependent topology has remained unidentified. 
Here we develop a nonlocal geometric-compatibility theory that derives a continuum free-energy functional for an anisotropic supramolecular assembly directly from the discrete packing of peptide building blocks.
A microscopic lattice shear angle $\gamma$ couples the macroscopic curvature $\kappa$ and torsion $\Omega$ into a single geometric mismatch, $\Delta=\kappa\sin\gamma-\Omega\cos\gamma$.
The resulting local bending–torsion energy scales linearly with the ribbon width $W$, while bending–torsion dispersion and stretching terms scale as $W^3$ and $W^5$, respectively.
The theory predicts that orthogonal packing cannot activate curvature, whereas shear breaks the curvature-inversion symmetry and selects the macroscopic handedness through the sign law $\operatorname{sgn}\kappa^{*}=\operatorname{sgn}(\sin 2\gamma)$. 
In the wide-ribbon limit, geometric compatibility locks the macroscopic pitch angle to the molecular shear angle, $\theta_{\mathrm{pitch}}=\gamma$, and yields analytical expressions for the tube radius and pitch, thereby predicting a characteristic terminal diameter for peptide nanotubes.
The theory further predicts a transient pitch overshoot near the twisted-to-helical transition. Quantitative agreement with published peptide nanotubes, amphiphilic nanoribbons, and macroscopic strips data supports the framework, which inverts naturally: mesoscopic morphology becomes a probe of otherwise inaccessible molecular packing and interaction parameters.
\end{abstract}

\maketitle

\section{Introduction}

Molecules with a single handedness self-assemble into diverse supramolecular architectures, including twisted ribbons, helical ribbons, and nanotubes~\cite{Fitzpatrick2017,Adamcik2010,Oda1999,Zastavker1999,Reches2003,Schnur1993,Liu2015,Barclay2014}. 
These morphologies can occur within the same molecular system, either as successive states during growth or as coexisting structures with distinct widths~\cite{Ziserman2011,Adamcik2011,Uesaka2014,Ziserman2011b,Zhao2021}. 
Because the diameter, pitch, handedness, and internal cavity of peptide nanotubes directly determine their mechanical response, molecular transport, encapsulation capacity, and templating function~\cite{Scanlon2008,AdlerAbramovich2014,Levin2020,Shimizu2005}, a quantitative theory that predicts these geometric quantities from molecular packing would transform nanotube fabrication from empirical tuning of peptide sequences, solvent conditions, and assembly protocols ~\cite{Tarabout2011,Zhao2013,Kim2010,Zhao2015,Li2022,Valery2003,Hamley2013,Levin2014} into rational design. 
Despite extensive experimental characterization, a predictive framework linking molecular details to nanotube geometry remains elusive.

Current theoretical descriptions of chiral peptide assemblies fall broadly into two categories: continuum elastic models and bottom-up molecular models. 
Continuum elastic models include the helicoid-to-spiral buckling theory~\cite{Ghafouri2005}, the general elasticity of non-Euclidean plates~\cite{Efrati2009} and its applications to chiral seed pods and supramolecular ribbons~\cite{Armon2011,Armon2014,Zhang2019}, and the shape-selection theory of twist-nematic-elastomer ribbons~\cite{Sawa2011}. 
Although based on different physical mechanisms, these models generally prescribe a preferred metric, reference curvature, or effective incompatibility phenomenologically, and often assume the same elastic response in all in-plane directions.
Their continuum parameters are therefore not readily traceable to specific peptide--peptide interactions. 
In contrast, bottom-up molecular models retain molecular or chemical information, linking peptide interactions to tape or fibril formation~\cite{Aggeli2001,Nyrkova2000}, and reproducing polymorphic morphologies through Monte Carlo simulations~\cite{Selinger2004}. 
However, they typically lack an analytical, width-dependent description that connects molecular packing to macroscopic curvature, torsion, and size selection. 
In our previous dynamic hierarchical model~\cite{Deng2015}, we identified the mismatch between longitudinal growth and lateral stacking as a microscopic source of internal frustration, suggesting that geometric frustration could provide the missing bridge between discrete molecular packing and macroscopic morphology. 
More broadly, geometric frustration has emerged as a unifying framework for self-assembly, linking incompatible local order to polymorphism, modulated structures, and finite-size selection~\cite{Grason2016,Hagan2021,Selinger2022}. 
Computational, asymptotic, and discrete-particle studies have further demonstrated frustration-induced ribbon--tubule transitions, width-dependent energy scaling, stress accumulation, and size-selective assembly~\cite{Gruziel2015,Levin2021,Hall2023,Wang2025}. 
These advances reveal the potential of geometric frustration to unify molecular packing, morphology, and size selection across diverse assemblies. 
Nevertheless, a predictive theory that derives the relevant continuum free-energy functional directly from the anisotropic packing geometry of a specific molecular lattice remains unavailable.

Three fundamental questions therefore remain open.
(i)~\emph{Activation}: which microscopic packing variable converts the width-driven relaxation of twist into a stable normal curvature, thereby creating the tube at all? 
(ii)~\emph{Handedness}: how does molecular chirality select the macroscopic winding direction, and why do mirror-image molecules assemble into nanotubes with opposite winding directions but the same diameter?
(iii)~\emph{Size selection}: how do molecular packing and elasticity select the characteristic terminal diameter and pitch of a peptide nanotube? 

Here we address all three questions within a unified geometric-compatibility framework that coarse-grains the packing incompatibility of discrete peptide building blocks into a continuum free-energy functional. 
Each peptide carries an orthonormal molecular frame aligned with the backbone, hydrogen-bonding, and side-chain directions. 
A microscopic lattice shear angle $\gamma$---the deviation of side-chain stacking from orthogonality---couples curvature and torsion through the geometric mismatch $\Delta=\kappa\sin\gamma-\Omega\cos\gamma$. 
This quantity provides a continuum measure of the mismatch between molecular positions preferred by different paths of longitudinal and lateral packing. 
Incorporating this mismatch into the local elastic energy and integrating across the ribbon width yields three contributions that scale as $W$, $W^3$, and $W^5$, corresponding to local bending–torsion elasticity, bending–torsion dispersion, and stretching frustration, respectively. 
Nondimensionalization then reduces the model to four dimensionless control parameters. 
The theory predicts that orthogonal packing suppresses torsion but can never activate curvature, resolving question (i): the lattice shear angle is the missing variable. 
Shear breaks the curvature-inversion symmetry of the flat twisted state and generates a signed curvature bias governed by the exact sign law $\operatorname{sgn}\kappa^{*}=\operatorname{sgn}(\sin 2\gamma)$ within an identified stability regime, resolving question (ii); an exact mirror symmetry guarantees that enantiomeric lattices produce equal-radius, opposite-handed tubes. 
In the wide-ribbon limit the stretching penalty forces $\Delta\to 0$, which locks the macroscopic pitch angle to the molecular shear angle, $\theta_{\mathrm{pitch}}=\gamma$, and yields analytical radius and pitch expressions involving only the intrinsic torsion, the bending-to-torsion modulus ratio, and $\gamma$, resolving question (iii) and identifying the packing and elastic parameters that set the terminal nanotube diameter.
The theory additionally predicts a transient pitch overshoot near the twisted-to-helical transition, and it is invertible: measured radii, pitches, and transition widths quantitatively constrain the microscopic packing parameters, as we demonstrate against published data on amphiphilic nanoribbons~\cite{Zhang2019}, macroscopic strips~\cite{Armon2011}, and homologous peptide bolaamphiphiles~\cite{Zhao2018}. 
The hierarchy of width-dependent elastic energies is consistent with previous asymptotic theories of frustrated ribbons~\cite{Levin2021}. 
Furthermore, we derive the coefficients of the width-dependent energy terms in terms of the peptide packing geometry and elastic moduli, with the lattice shear angle governing the coupling between curvature and torsion.
The resulting free energy identifies the conditions under which shear selects the sign of the induced curvature and drives the ribbon toward a developable configuration. 
It also provides a forward map from packing and elastic parameters to ribbon morphology, which can be inverted to constrain those parameters from structural measurements.

\section{From discrete molecular packing to an effective free-energy functional}

\subsection{Molecular frame and discrete interaction model}

Experiments show that peptide assemblies with high aspect ratios share a common molecular organization based on $\beta$-sheet packing~\cite{Aggeli2001,Pouget2010,Lu2003,Nelson2005} [Fig.~\ref{fig:multiscale}(a)]. We idealize each peptide as a rigid cuboid carrying an orthonormal material frame $\{\mathbf{e}_1,\mathbf{e}_2,\mathbf{e}_3\}$ with $\mathbf{e}_i\cdot\mathbf{e}_j=\delta_{ij}$, where $\mathbf{e}_1$ aligns with the backbone, $\mathbf{e}_2$ with the hydrogen-bonding direction that drives tape elongation, and $\mathbf{e}_3$ with the side-chain direction that mediates lateral stacking [Fig.~\ref{fig:multiscale}(b)]. The actual molecular frame need not be perfectly orthogonal; the orthonormal construction serves as the reference relative to which packing deviations are measured.

Let $\alpha$ label tapes and $i$ label molecules along a tape.
The position and local material frame of molecule $(\alpha,i)$ are denoted by $\mathbf{r}^{\alpha,i}$ and $\mathbf{e}^{\alpha,i}=\{\mathbf{e}_1^{\alpha,i},\mathbf{e}_2^{\alpha,i},\mathbf{e}_3^{\alpha,i}\}$, respectively.
In the preferred stress-free arrangement within a tape, neighboring molecules satisfy $\mathbf{r}^{\alpha,i+1}-\mathbf{r}^{\alpha,i} =a\mathbf{e}_2^{\alpha,i}$, where $a$ is the intermolecular spacing, and their frames differ by an intrinsic rotation of angle $\theta$, with the local tape direction $\mathbf{e}_2^{\alpha,i}$ as the rotation axis.
Across adjacent tapes, the preferred separation is $\mathbf{r}^{\alpha+1,i}-\mathbf{r}^{\alpha,i} =d\mathbf{e}_3^{\alpha,i}$, where $d$ is the inter-tape spacing, with locally aligned frames.
Considering that there are only nearest-neighbor interactions between peptides~\cite{Deng2021}, the discrete interaction energy can be written as
\begin{equation}
\begin{split}
E_{\mathrm{tot}}=\sum_{\alpha,i}\Big[&E_{\mathrm{H}}(\mathbf{r}^{\alpha,i},\mathbf{r}^{\alpha,i+1},\mathbf{e}^{\alpha,i},\mathbf{e}^{\alpha,i+1})\\+&E_{\mathrm{S}}(\mathbf{r}^{\alpha,i},\mathbf{r}^{\alpha+1,i},\mathbf{e}^{\alpha,i},\mathbf{e}^{\alpha+1,i})\Big],
\end{split}
\label{eq:Ediscrete}
\end{equation}
where $E_{\mathrm{H}}$ is the hydrogen-bonding energy between neighboring peptides within a tape, and $E_{\mathrm{S}}$ is the side-chain interaction energy between neighboring peptides on adjacent tapes.
We focus on assemblies one molecule thick, represented as a two-dimensional surface of laterally stacked tapes [Fig.~\ref{fig:multiscale}(c)].

\subsection{Microscopic origin of geometric frustration}

The geometric incompatibility between the preferred arrangements imposed by hydrogen bonding within tapes and side-chain interactions between tapes is clearly shown in a four-molecule unit [Fig.~\ref{fig:multiscale}(c)]. 
The equilibrium position of molecule $(\alpha+1,i+1)$ based on molecule $(\alpha,i)$ can be reached along two paths: first along the hydrogen-bonding direction and then along the local side-chain direction, or in reverse order. 
Both paths lead to the same final molecular frame,
$\mathbf{e}^{\alpha,i}\operatorname{rot}(\theta)$,
but generally predict different positions:
\begin{equation}
\begin{split}
\mathbf{r}_{Red Path}
=\mathbf{r}^{\alpha,i}+d\mathbf{e}_3^{\alpha,i}+a\mathbf{e}_2^{\alpha+1,i},\\
\qquad
\mathbf{r}_{Green Path}
=\mathbf{r}^{\alpha,i}+a\mathbf{e}_2^{\alpha,i}+d\mathbf{e}_3^{\alpha,i+1}.
\end{split}
\label{eq:Diffpos}
\end{equation}
Because adjacent tapes have locally aligned frames,
$\mathbf{e}_2^{\alpha+1,i}=\mathbf{e}_2^{\alpha,i}$,
their positional mismatch is
\begin{equation}
\delta_{\mathrm{mic}}
=\mathbf{r}_{Red Path}-\mathbf{r}_{Green Path}
=d\left(\mathbf{e}_3^{\alpha,i}-\mathbf{e}_3^{\alpha,i+1}\right).
\label{eq:deltamic}
\end{equation}
This mismatch arises because intrinsic twist rotates the side-chain direction between successive molecules within a tape, so that $\mathbf{e}_3^{\alpha,i+1}\neq\mathbf{e}_3^{\alpha,i}$ and it is the microscopic origin of geometric frustration in the assembly. 
The discrete molecular model clarifies the origin of geometric frustration but is cumbersome for analyzing width-dependent morphology. 
We therefore coarse-grain the molecular array into a stack of elastic tapes.

\subsection{Continuum elastic description of stacked tapes}

Each tape is represented by a material line $\mathbf{r}_\alpha(s)$ with material frame, where $s$ is arclength. The free energy of a ribbon comprising $N_{\mathrm{tape}}$ tapes is $F_{\mathrm{tot}}=F_{\mathrm{elastic}}+F_{\mathrm{stacking}}$ with
\begin{equation}
F_{\mathrm{elastic}}=\sum_{\alpha=1}^{N_{\mathrm{tape}}}\int ds\, \left[\frac{C}{2}\big(\Omega_\alpha-\Oh\big)^2+\frac{B}{2}\kappa_\alpha^2+\frac{K_\parallel}{2}\epsilon_\alpha^2\right],
\label{eq:Felastic}
\end{equation}
where $\Oh>0$ is the intrinsic material torsion inherited from the microscopic chiral rotation $\theta$, $\Omega_\alpha$, $\kappa_\alpha$ and $\epsilon_\alpha$ are the local torsion, curvature and longitudinal tensile strain of tape \(\alpha\), respectively.
$C$, $B$, and $K_\parallel$ are the torsional, bending, and longitudinal stretching moduli [Fig.~\ref{fig:multiscale}(d)]. 
The stacking free energy between neighboring tapes, $F_{\mathrm{stacking}}=\sigma<0$, represents attractive inter-tape cohesion; we assume it is strong enough to maintain an aggregate of large width and focus on the elastic and geometric costs that determine morphology.

\subsection{Widthwise continuum limit and the frustration parameter}

We replace the discrete tape label \(\alpha\) with a continuous widthwise coordinate $w\in[-W/2,W/2]$, where $W$ is the total ribbon width.
To describe the ribbon geometry, we introduce a Cosserat frame $\{\mathbf{t},\mathbf{b},\mathbf{n}\}$ along the centerline $\mathbf{r}_0(s)$, with $\mathbf{t}\simeq\mathbf{e}_2$ the tape tangent, $\mathbf{b}\simeq\mathbf{e}_3$ the unsheared stacking direction, and $\mathbf{n}\simeq\mathbf{e}_1$ the surface normal. 
Assuming zero geodesic curvature, the frame evolves according to
\begin{equation}
\mathbf{t}'=\kappa\mathbf{n},\qquad
\mathbf{b}'=-\Omega\mathbf{n},\qquad
\mathbf{n}'=-\kappa\mathbf{t}+\Omega\mathbf{b},
\label{eq:cosserat}
\end{equation}
where a prime denotes differentiation with respect to the centerline arc length $s$, $\kappa$ is the normal curvature, and $\Omega$ is the material torsion. 
Following the straight-cross-section approximation adopted by Aggeli et al.~\cite{Nyrkova2000, Aggeli2001}, we represent the material line at a fixed coordinate $w$ as
\begin{equation}
\mathbf{R}(s,w)=\mathbf{r}_0(s)+w\,\mathbf{u}(s),
\label{eq:Materialline}
\end{equation}
where $\mathbf u(s)$ is the local unit vector along the lateral stacking direction.
This representation specifies each material line in terms of the centerline and the stacking direction.
To account for shear in lateral molecular packing, we introduce a lattice shear angle $\gamma$, defined as the deviation of the stacking direction from $\mathbf{b}$ toward $\mathbf{t}$. 
The resulting stacking direction is then
\begin{equation}
\mathbf{u}(s)=\sin\gamma\,\mathbf{t}(s)+\cos\gamma\,\mathbf{b}(s).
\label{eq:Posshear}
\end{equation}
For a uniform shear angle, differentiation using Eq.~\eqref{eq:cosserat} gives
\begin{equation}
\mathbf{u}'=\big(\kappa\sin\gamma-\Omega\cos\gamma\big)\mathbf{n}\equiv\Delta\,\mathbf{n}.
\label{eq:Diffshear}
\end{equation}
The scalar frustration parameter
\begin{equation}
\Delta=\kappa\sin\gamma-\Omega\cos\gamma
\label{eq:Delta}
\end{equation}
therefore measures the normal component of the change in the stacking direction along the centerline and provides a continuum measure of the microscopic positional mismatch in Eq.~\eqref{eq:deltamic}.
Its effect on longitudinal deformation follows directly from Eq.~\eqref{eq:Materialline}:
\begin{equation}
\frac{\partial\mathbf R}{\partial s}=\mathbf t+w\Delta\,\mathbf n,
\qquad
\left|\frac{\partial\mathbf R}{\partial s}\right|=\sqrt{1+w^2\Delta^2}.
\label{eq:strain}
\end{equation}
Thus, when $\Delta=0$, all material lines retain the centerline longitudinal spacing. When $\Delta\neq0$, material lines away from the centerline undergo width-dependent extension, linking microscopic packing incompatibility to accumulated elastic strain.

\subsection{Effective free-energy functional}
Let $q=w\Delta$. Expanding the expressions in Appendix~A through fourth order in $q$ gives
\begin{align}
\epsilon_w&=\tfrac12 q^2-\tfrac18 q^4+O(q^6),
\label{eq:strain_expansion}\\
\kappa_w^2&=\kappa^2+(\Omega^2-\kappa^2)q^2 \notag\\&\quad+(\kappa^2-2\Omega^2)q^4+O(q^6),
\label{eq:curvature_expansion}\\
(\Omega_w-\Omega_0)^2&=(\Omega-\Omega_0)^2-2\Omega(\Omega-\Omega_0)q^2 \notag\\&\quad+(3\Omega^2-2\Omega\Omega_0)q^4+O(q^6).
\label{eq:torsion_expansion}
\end{align}
These expansions are valid across the ribbon when $W|\Delta|/2\ll1$.

The elastic energy density at widthwise position $w$ is
\begin{equation}
e_w=\frac{B}{2}\kappa_w^2   +\frac{C}{2}(\Omega_w-\Omega_0)^2 +\frac{K_\parallel}{2}\epsilon_w^2,
\label{eq:material_line_energy}
\end{equation}
where $B$, $C$, and $K_\parallel$ are the bending, torsional, and longitudinal stretching stiffnesses, respectively.
Since $\epsilon_w^2=q^4/4+O(q^6)$, stretching first contributes at order $q^4$. 
We therefore retain all three energy contributions through this order.

Integrating the $q^0$, $q^2$, and $q^4$ terms across $w\in[-W/2,W/2]$ gives the free energy per unit centerline length through order $W^5$:
\begin{equation}
F_{\leq 5}=F^{(1)}+F^{(3)}+F^{(5)},
\label{eq:width_expansion}
\end{equation}
where the superscripts denote powers of $W$ and
\begin{align}
F^{(1)}&=\frac{W}{2}\left[B\kappa^2+C(\Omega-\Omega_0)^2\right],
\label{eq:F_W1}\\
F^{(3)}&=\frac{W^3\Delta^2}{24} \Bigl[B(\Omega^2-\kappa^2) \notag\\&\qquad\qquad-2C\Omega(\Omega-\Omega_0)\Bigr],
\label{eq:F_W3}\\
F^{(5)}&=\frac{W^5\Delta^4}{640}\Bigl[K_\parallel+4B(\kappa^2-2\Omega^2) \notag\\&\qquad\qquad+4C(3\Omega^2-2\Omega\Omega_0)\Bigr].
\label{eq:full_W5}
\end{align}

The $W$ term is the local bending and torsional energy.
The $W^3$ term is the leading dispersion correction due to the variation of curvature and torsion across the ribbon.
The $W^5$ term combines the next-order bending and torsional dispersion corrections with the leading longitudinal stretching energy.
After factoring out $W^5\Delta^4/640$, these contributions are $4B(\kappa^2-2\Omega^2)$, $4C(3\Omega^2-2\Omega\Omega_0)$, and $K_\parallel$, respectively.

As demonstrated in the peptide molecular model of R\"uter et al.~\cite{Ruter2020}, the axial stretching stiffness is significantly larger than those of bending and torsion, because the stretching deforms all interpeptide hydrogen bonds more strongly. 
When $|\kappa|$ and $|\Omega|$ are of order $\Omega_0$ or smaller, the relative size of the $W^5$ dispersion corrections is set by $B\Omega_0^2/K_\parallel$ and $C\Omega_0^2/K_\parallel$. 
Using representative $A_nK$ parameters at $(\kappa,\Omega)=(0,\Omega_0)$ and assuming $B\simeq C$,  each dispersion correction is of order $1\%$ of the stretching term.

\begin{figure*}[t]
\includegraphics[width=0.9\textwidth]{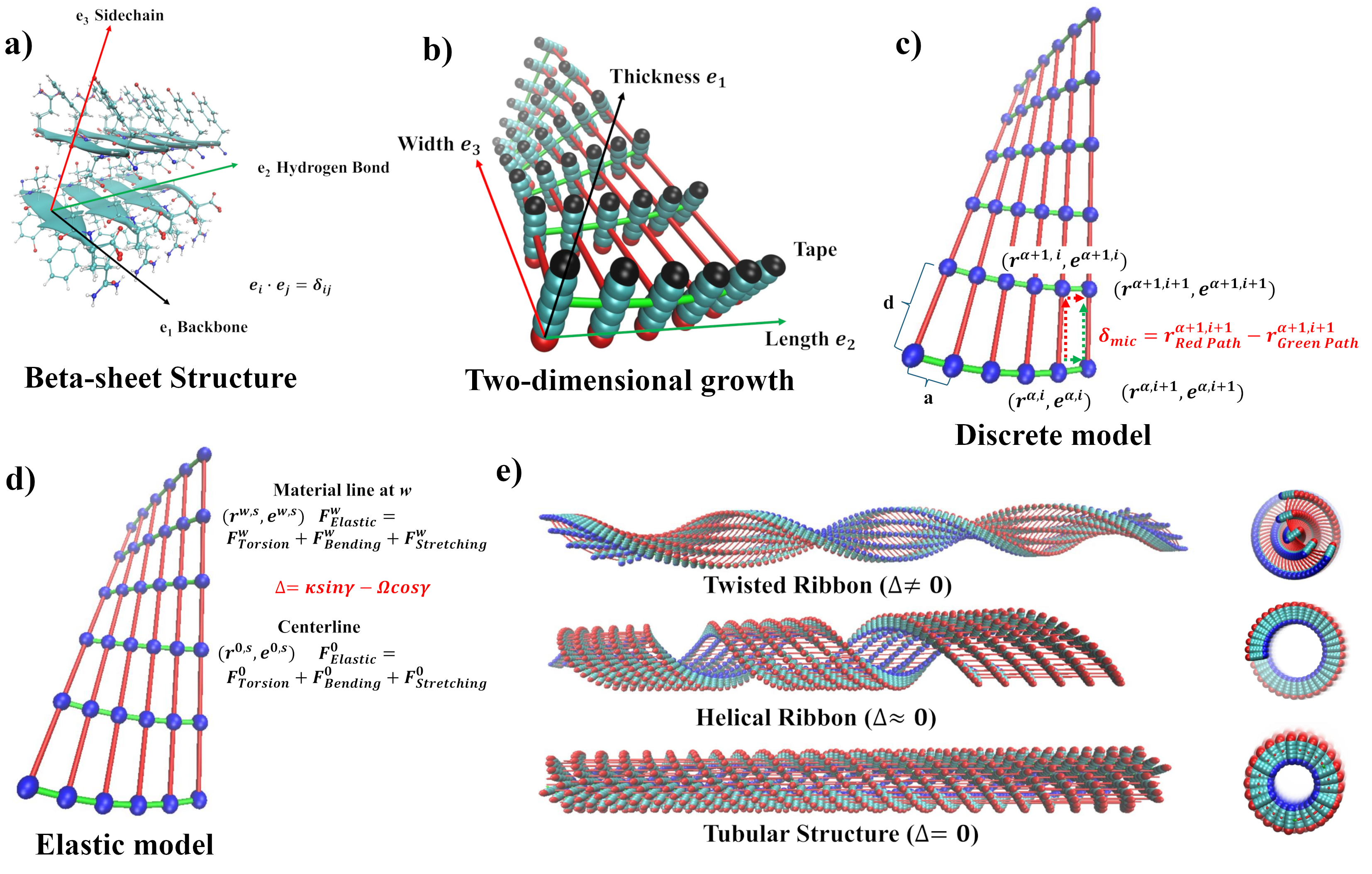}
\caption{Multiscale representation of chiral peptide self-assembly. (a) Molecular $\beta$-sheet structure and local molecular axes. (b) Two-dimensional growth through hydrogen-bond-mediated tape elongation and side-chain-mediated lateral stacking. (c) Discrete molecular model and the path-dependent packing mismatch $\delta_{\mathrm{mic}}$. (d) Continuum elastic representation of the stacked tapes and mismatch $\Delta$. (e) Representative twisted-ribbon, helical-ribbon, and tubular morphologies classified by the frustration parameter $\Delta$.}
\label{fig:multiscale}
\end{figure*}

To simplify the subsequent analysis, we retain the leading stretching term and neglect only the next dispersion corrections at order $W^5$.
Retaining the $W$ and $W^3$ terms and the leading stretching contribution gives the effective free energy
\begin{equation}
\begin{aligned}
F_{\rm eff}(W,\kappa,\Omega)&=F_{\rm local}+F_{\rm disp}+F_{\rm stretch}\\&=F^{(1)}+F^{(3)}+YW^5\Delta^4,
\qquad Y=\frac{K_\parallel}{640}.
\end{aligned}
\label{eq:effective_free_energy}
\end{equation}
This width hierarchy establishes the quantitative link between molecular chirality, molecular packing, assembly width, and global morphology [Fig.~\ref{fig:multiscale}(e)].

\section{Nondimensionalization and the energy landscape}

\subsection{Characteristic scales and reduced functional}

The functional Eq.~\eqref{eq:effective_free_energy} contains two state variables, $\kappa$ and $\Omega$, and six material or control quantities, $B$, $C$, $Y$, $\Oh$, $\gamma$, and $W$. 
Using the intrinsic torsion $\Omega_0$ as the characteristic deformation scale, the local bending–torsion and stretching-frustration terms give the energy scales $F_{\mathrm{local}}\sim CW\Omega_0^2$ and $F_{\mathrm{stretch}}\sim YW^5\Omega_0^4$, respectively.
Equating these scales defines a characteristic crossover width,
\begin{equation}
W_{\rm c}=\left(\frac{C}{Y\,\Oh^{2}}\right)^{1/4}.
\label{eq:Wc}
\end{equation}
For $W\ll W_{\rm c}$, local bending and torsional elasticity primarily determine the ribbon morphology.
As $W$ approaches and exceeds $W_{\rm c}$, the rapidly increasing stretching penalty becomes important and drives the ribbon to reduce its geometric mismatch.
We should emphasize that $W_{\rm c}$ is a reference crossover scale, not the exact critical width of a morphological transition; thresholds must be determined from the stationarity and stability of the complete free energy functional. 
Using $W_{\rm c}$ and $\Oh^{-1}$ as length scales and normalizing by $F_0=\tfrac{1}{2}CW\Oh^2$ (strictly positive and independent of the state variables, hence irrelevant to the minimizers), we obtain
\begin{equation}
F_{\rm eff}=F_0\,\free(\kappa,\Omega;W),
\label{eq:Freduced}
\end{equation}
\begin{equation}
\boxed{\;
\free=\big(\Omega-1\big)^2+\nu\kappa^2+\beta W^2\Delta^2\,\Phi(\kappa,\Omega)+2W^4\Delta^4\;}
\label{eq:freduced}
\end{equation}
where all symbols denote dimensionless (reduced) quantities, and
\begin{equation}
\Delta=\kappa\sin\gamma-\Omega\cos\gamma,\qquad
\Phi=\frac{\nu}{2}\big(\Omega^2-\kappa^2\big)-\Omega\big(\Omega-1\big),
\label{eq:DeltaPhi}
\end{equation}
\begin{equation}
\nu=\frac{B}{C},\qquad
\beta=\frac{1}{6}\,\Oh^{2}W_{\rm c}^{2}.
\label{eq:nubeta}
\end{equation}
The modulus ratio $\nu$ measures bending versus torsional modulus; the parameter $\beta$ couples the microscopic chiral pitch, $\Oh^{-1}$, to the macroscopic crossover width $\Wc$. 
In the reduced free energy \free, the local term is therefore independent of width, while the dispersion and stretching terms have prefactors of order $W^2$ and $W^4$, respectively.
As the ribbon widens, even a small fixed mismatch incurs an increasingly large stretching penalty.
After the reduction, the entire morphology is controlled by only four dimensionless parameters, $W$, $\nu$, $\beta$, and $\gamma$.

\subsection{Energy landscape and residual geometric frustration}

\begin{figure*}[t]
\includegraphics[width=0.9\textwidth]{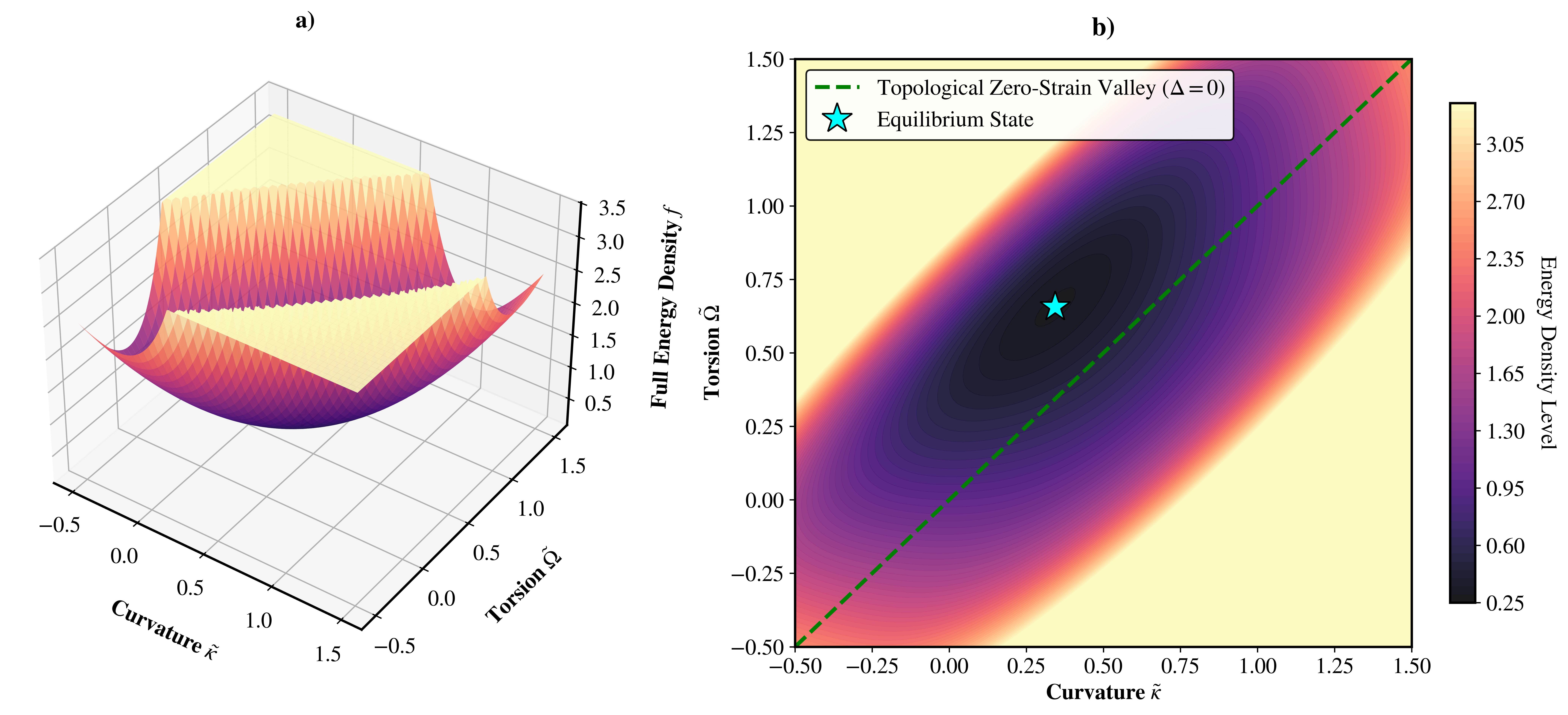}
\caption{Representative dimensionless energy landscape at $W=1.8$, $\gamma=45^\circ$, and $\beta=0.1$. (a) Three-dimensional free-energy surface over the $(\kappa,\Omega)$ plane. (b) Contour map showing the equilibrium state and the zero-frustration line $\Delta=0$; the valley follows the gradual direction parallel to the line.}
\label{fig:landscape}
\end{figure*}

For fixed $(W,\nu,\beta,\gamma)$ the reduced free energy Eq.~\eqref{eq:freduced} forms a single anisotropic basin over the $(\kappa,\Omega)$ plane [Fig.~\ref{fig:landscape}(a)]: gradual along the zero-frustration line $\Delta=0$ and steep normal to it [Fig.~\ref{fig:landscape}(b)]. 
At finite width the equilibrium point $(\kappa^{*},\Omega^{*})$ lies off this line, reflecting the competition between local elastic preferences and nonlocal geometric frustration that determines the equilibrium morphology. 
Suppose, for contradiction, that $\Delta^{*}=0$: since the nonlocal terms are proportional to $\Delta^2$ and $\Delta^4$, both their values and first derivatives vanish there, and the stationarity conditions reduce to those of the local energy alone, $\kappa^{*}=0$ and $\Omega^{*}=1$. 
At that point, however, $\Delta(0,1)=-\cos\gamma\neq 0$ for generic $\gamma$. The local ground state and the zero-frustration condition are thus mutually incompatible: a finite-width aggregate cannot simultaneously restore every off-center tape and eliminate the collective packing mismatch. 
The equilibrium state necessarily retains a residual frustration $\Delta^{*}\neq 0$, and the accumulation of this residual strain with increasing width supplies the mechanical driving force for the morphological transitions analyzed next.

\section{Shear-activated morphological transitions}
\label{sec:transitions}

\subsection{Variational equilibrium and nonlinear bending--torsion coupling}

At any prescribed width, the equilibrium morphology minimizes $\free$ with respect to $\kappa$ and $\Omega$:
\begin{align}
\frac{\partial\free}{\partial\kappa}&=2\nu\kappa+\frac{\partial\free_{\mathrm{disp}}}{\partial\kappa}+8W^4\Delta^3\sin\gamma=0,\label{eq:statkappa}\\[2pt]
\frac{\partial\free}{\partial\Omega}&=2\big(\Omega-1\big)+\frac{\partial\free_{\mathrm{disp}}}{\partial\Omega}-8W^4\Delta^3\cos\gamma=0.\label{eq:statOmega}
\end{align}
For $\sin\gamma\neq 0$, eliminating the stretching term between Eqs.~\eqref{eq:statkappa} and \eqref{eq:statOmega} yields a generalized bending--torsion relation,
\begin{equation}
\Omega=1-\nu\kappa\cot\gamma-\frac{1}{2}\frac{\partial\free_{\mathrm{disp}}}{\partial\Omega}-\frac{1}{2}\cot\gamma\,\frac{\partial\free_{\mathrm{disp}}}{\partial\kappa}.
\label{eq:bendtwist}
\end{equation}
If the dispersion contribution is neglected, curvature and torsion are linearly locked through $\Omega=1-\nu\kappa\cot\gamma$, independently of width; dispersion breaks this linear locking through a nonlinear, state-dependent correction. 
The stable solutions of the coupled equations cannot be obtained analytically at finite width,  which are therefore calculated numerically, as presented below.

\subsection{Orthogonal packing: twist suppression without bending}

For an orthogonal widthwise packing, $\gamma=0^\circ$, the mismatch reduces to $\Delta=-\Omega$ and every curvature-dependent term contains only even powers of $\kappa$: the energy is invariant under curvature inversion, $\free(\kappa)=\free(-\kappa)$. The curvature stationarity condition becomes
\begin{equation}
\frac{\partial\free}{\partial\kappa}=\nu\kappa\Big(2-\beta W^2\Omega^2\Big)=0,
\label{eq:orthokappa}
\end{equation}
and along the stable branch the admissible solution is $\kappa^{*}=0$. Increasing width cannot activate curvature; the assembly instead reduces its torsion to avoid the rapidly growing stretching cost $\free_{\mathrm{stretch}}=2W^4\Omega^4$, so $\Omega^{*}$ decreases monotonically and approaches zero in the wide-ribbon limit [Fig.~\ref{fig:branches}(a)]. An orthogonal lattice therefore evolves from a twisted ribbon toward an achiral flat sheet, never toward a tube: \emph{without microscopic shear, width-driven stress relaxation cannot create a tube}.

\subsection{Sheared packing: activation of curvature}

\begin{figure*}[t]
\includegraphics[width=0.9\textwidth]{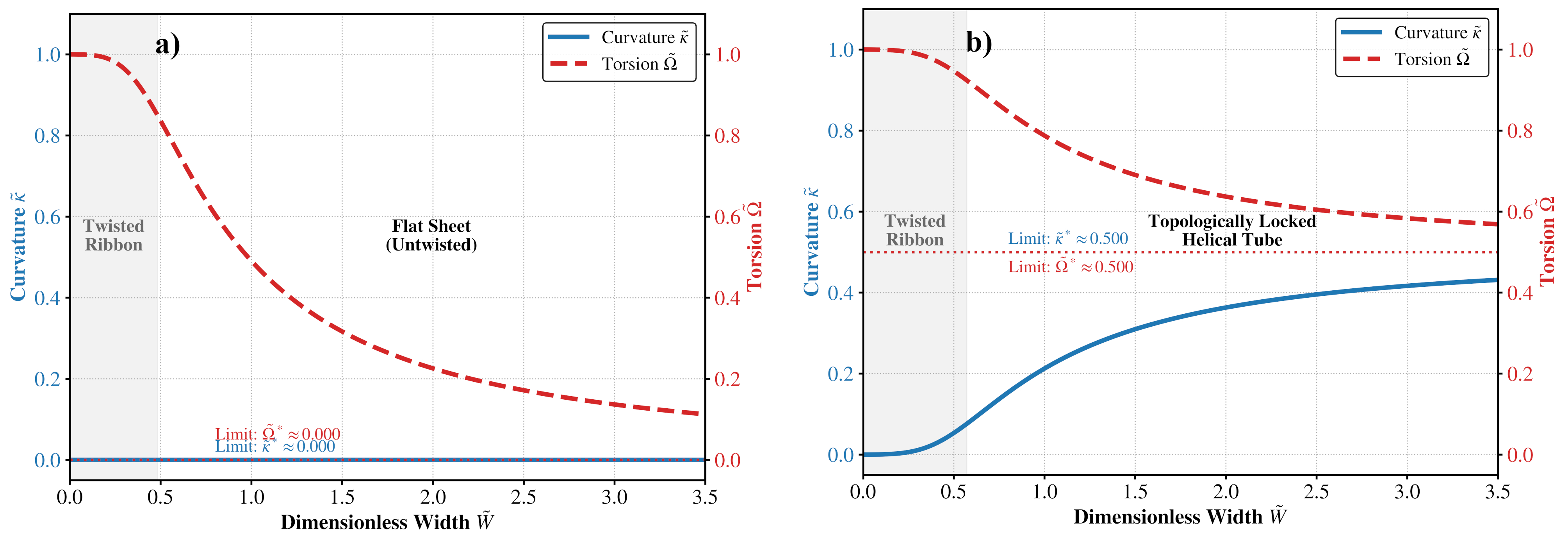}
\caption{Equilibrium dimensionless curvature (blue curves) and torsion (red curves) versus dimensionless width for $\nu=1$ and $\beta=0.15$. (a) Orthogonal packing, $\gamma=0^\circ$: curvature remains zero while torsion decays toward the flat-sheet state. (b) Sheared packing, $\gamma=45^\circ$: curvature is activated and both variables approach the asymptotic value $1/2$ (dashed lines).}
\label{fig:branches}
\end{figure*}

The situation changes qualitatively when the packing is sheared. For $\gamma=45^\circ$, $\Delta=(\kappa-\Omega)/\sqrt{2}$, and the quartic stretching term generates odd cross-couplings proportional to $\kappa\Omega^3$ and $\kappa^3\Omega$, breaking the curvature-inversion symmetry. 
Explicitly,
\begin{equation}
\left.\frac{\partial\free_{\mathrm{stretch}}}{\partial\kappa}\right|_{\kappa=0}=-8W^4\Omega^3\cos^3\gamma\,\sin\gamma\neq 0
\label{eq:stretchdrive}
\end{equation}
for finite torsion and generic $\gamma$, so the state $(0,\Omega)$ is no longer stationary and a finite normal curvature is activated at finite width. 
The numerical branch in Fig.~\ref{fig:branches}(b) shows the curvature rising rapidly over a finite width interval while the torsion decreases faster than in the orthogonal case; for $\gamma=45^\circ$ and $\nu=1$ both approach the analytical limit $1/2$ derived below. 
The assembly thus redirects the stress of torsional relaxation into normal bending, converting a twisted ribbon into a helical or tubular morphology.

\subsection{Wide-ribbon limit and geometric locking}

As the ribbon width $W$ increases beyond the characteristic width,  the stretching term dominates and minimization drives $\Delta\to 0$, imposing the asymptotic locking condition $\kappa/\Omega\to\cot\gamma$. 
Minimizing the local energy $\free_{\mathrm{local}}$ subject to this constraint gives
\begin{equation}
\Omega_\infty=\frac{1}{1+\nu\cot^2\gamma},\qquad
\kappa_\infty=\frac{\cot\gamma}{1+\nu\cot^2\gamma},
\label{eq:asymptotic}
\end{equation}
which for $\gamma=45^\circ$, $\nu=1$ gives $\kappa_\infty=\Omega_\infty=1/2$, in agreement with the numerical solution. 
In the orthogonal limit $\gamma\to 0$, both collapse to zero, recovering the flat sheet. 
Microscopic shear is thus the essential mechanism that converts accumulated twist-relaxation stress into stable normal curvature and stabilizes three-dimensional assembly morphologies.

\section{Shear-induced chiral symmetry breaking}

\subsection{Microscopic chirality versus macroscopic handedness}

Microscopic twist chirality originates from the stereochemistry of the peptide and is encoded by the intrinsic torsion $\Oh>0$. 
Macroscopic helical chirality, by contrast, is the direction in which the ribbon winds in space; in the Cosserat description it is represented by the signed normal curvature $\kappa$, whose two signs correspond to mirror-related helical branches~\cite{Selinger2001,Yang2018}. 
The distinction matters because a microscopically chiral tape need not form a macroscopically chiral tube: as shown above, an orthogonal lattice relaxes its twist without ever activating curvature. 
A finite lattice shear angle $\gamma$ is required to convert torsional frustration into a signed bending response.

\subsection{Sign law for local curvature}

To examine the initial tendency of the ribbon to bend, we first hold the curvature fixed at $\kappa=0$ and allow the torsion to relax. 
The resulting torsion $\Omega_f$ is a local minimum of the reduced free energy at fixed zero curvature and satisfies
\begin{equation}
\left.\frac{\partial \free}{\partial\Omega}\right|_{\kappa=0,\,\Omega=\Omega_f}=0.
\label{eq:Omegaf}
\end{equation}
Using this state as a reference, we ask whether a small bend lowers the free energy and which sign of curvature is favored.
We define the curvature-driving force $\free_{\mathrm{drive}}$ as the negative slope of the reduced free energy with respect to curvature at this reference state:
\begin{equation}
\free_{\mathrm{drive}}\equiv-\left.\frac{\partial \free}{\partial\kappa}\right|_{\kappa=0,\,\Omega=\Omega_f}.
\label{eq:fdrive-def}
\end{equation}
A positive $\free_{\mathrm{drive}}$ favors bending toward positive $\kappa$, while a negative value favors bending toward negative $\kappa$.
Evaluating Eq.~\eqref{eq:fdrive-def} gives
\begin{equation}
\free_{\mathrm{drive}}= 8W^4\Omega_f^3\cos^3\gamma\,\sin\gamma+ 2\beta W^2\Omega_f\sin\gamma\cos\gamma\,\Phi_f,
\label{eq:fdrive}
\end{equation}
where
\begin{equation}
\Phi_f= \Phi(0,\Omega_f)= \Omega_f\left(1-\Omega_f+\frac{\nu}{2}\Omega_f\right).
\end{equation}
Using $2\sin\gamma\cos\gamma=\sin 2\gamma$, the drive factorizes as
\begin{equation}
\free_{\mathrm{drive}}=\sin 2\gamma\,\Omega_f P,
\label{eq:factored}
\end{equation}
with
\begin{equation}
P=4W^4\Omega_f^2\cos^2\gamma+\beta W^2\left(1-\Omega_f+\frac{\nu}{2}\Omega_f\right).
\label{eq:P}
\end{equation}
For $\nu>0$, $\beta>0$, and $W>0$, we consider the physically relevant zero-curvature branch, along which the stretching penalty reduces the torsion from its intrinsic value, such that $\Omega_f\leq 1$. 
The factor $1-\Omega_f+\frac{\nu}{2}\Omega_f$ is then positive, and hence $P>0$ provided $\Omega_f>0$. 
The sign of $\free_{\mathrm{drive}}$ is therefore determined by $\sin 2\gamma$.

To determine how this local energy bias induces curvature, we allow the torsion to relax to a local energy minimum at each curvature near $\kappa=0$.
Provided that
\begin{equation}
\left.\free_{\Omega\Omega}\right|_{(0,\Omega_f)}>0,
\label{eq:regular-torsion}
\end{equation}
the implicit function theorem guarantees a locally defined, smooth branch $\Omega=\Omega_{\mathrm{b}}(\kappa)$ satisfying
\begin{equation}
\Omega_{\mathrm{b}}(0)=\Omega_f,\qquad\free_{\Omega}\bigl(\kappa,\Omega_{\mathrm{b}}(\kappa)\bigr)=0.
\label{eq:torsion-branch}
\end{equation}
Along this branch, the torsion is locally equilibrated, allowing the energy to be expressed as a function of curvature alone.
The corresponding reduced curvature energy is
\begin{equation}
g(\kappa)=\free\bigl(\kappa,\Omega_{\mathrm{b}}(\kappa)\bigr)=g_0-\free_{\mathrm{drive}}\kappa+\frac{1}{2}K_{\mathrm{eff}}\kappa^2+\mathcal{O}(\kappa^3),
\label{eq:reduced-curvature-energy}
\end{equation}
where
\begin{equation}
g'(0)=\left.\free_{\kappa}\right|_{(0,\Omega_f)}=-\free_{\mathrm{drive}},
\label{eq:gprime}
\end{equation}
and
\begin{equation}
K_{\mathrm{eff}}=g''(0)=\left[\free_{\kappa\kappa}-\frac{\free_{\kappa\Omega}^{\,2}}{\free_{\Omega\Omega}}\right]_{(0,\Omega_f)}.
\label{eq:Keff}
\end{equation}
Here, $K_{\mathrm{eff}}$ is the effective bending stiffness after torsional relaxation.
The second term in Eq.~\eqref{eq:Keff} reduces this stiffness because the torsion can adjust to accommodate changes in curvature. 
For the local expansion to describe a stable curvature response, the relaxed stiffness must remain positive. 
We therefore restrict the following analysis to $K_{\mathrm{eff}}>0$, for which $g(\kappa)$ is locally convex near $\kappa=0$.
For a sufficiently small curvature-driving force, the induced equilibrium curvature remains within this neighborhood, and minimization of Eq.~\eqref{eq:reduced-curvature-energy} gives
\begin{equation}
\kappa^*=\frac{\free_{\mathrm{drive}}}{K_{\mathrm{eff}}}+\mathcal{O}\bigl(\free_{\mathrm{drive}}^2\bigr).
\label{eq:kappa-weak-drive}
\end{equation}
Thus, for $\Omega_f>0$, $P>0$, and $K_{\mathrm{eff}}>0$, the sign of the induced curvature is determined, to leading order, by the lattice shear angle:
\begin{equation}
\operatorname{sgn}\kappa^*=\operatorname{sgn}\free_{\mathrm{drive}}=\operatorname{sgn}\bigl(\sin 2\gamma\bigr).
\label{eq:signlaw}
\end{equation}
Within this locally stable, small-curvature regime, the lattice shear angle therefore determines the sign of the emerging macroscopic curvature, providing a direct link between microscopic packing and macroscopic bending and addressing question (ii) posed in the Introduction.

It should be noted that the sign law applies under specific conditions. 
First, the expansion in Eq.~\eqref{eq:reduced-curvature-energy} is local and assumes that the curvature response is sufficiently weak. 
Second, $P>0$ is guaranteed for $\nu\geq 2$ with $\Omega_f>0$, or for $0<\nu<2$ with $0<\Omega_f<2/(2-\nu)$. 
Outside these ranges, sufficiently strong overtwist may reverse the sign of $P$ and invalidate the simple $\sin 2\gamma$ sign rule. 
Finally, the linear curvature bias vanishes at $\gamma=0$, $\gamma=\pm90^\circ$, or $\Omega_f=0$; these degenerate cases require a higher-order analysis.

\subsection{Odd curvature, even tube radius}

\begin{figure}[t]
\includegraphics[width=\columnwidth]{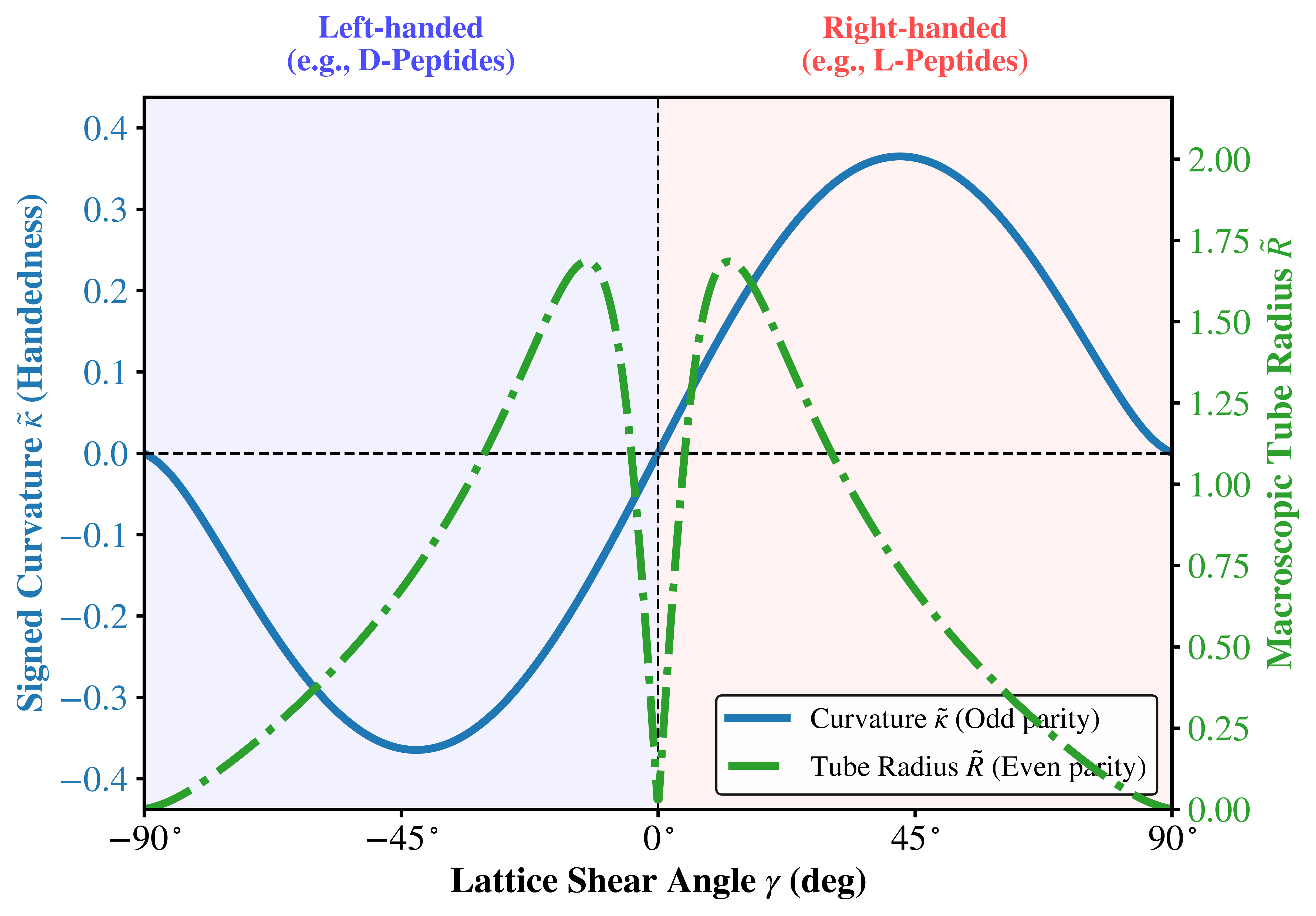}
\caption{Equilibrium signed curvature (left axis) and macroscopic helical radius (right axis) versus lattice shear angle for $W=2$, $\nu=1$, and $\beta=0.15$. The curvature is odd under shear reversal, $\kappa^{*}(-\gamma)=-\kappa^{*}(\gamma)$, whereas the radius is even, $R(-\gamma)=R(\gamma)$.}
\label{fig:parity}
\end{figure}

An analysis of mirror symmetry suggests that the curvature-selection mechanism extends beyond the onset of bending, consistent with our numerical results.
The effective reduced energy is invariant under the simultaneous mirror transformation, $(\gamma,\kappa,\Omega)\to(-\gamma,-\kappa,\Omega)$.
Under this transformation, $\kappa\sin\gamma$ and $\Omega\cos\gamma$ are unchanged, so the mismatch $\Delta$ is unchanged.
Since $\kappa^2$ and $\Omega$ are also unchanged, every term in $f$ is invariant.
Consequently, mirror-related equilibrium branches satisfy
\begin{equation}
\kappa^{*}(-\gamma)=-\kappa^{*}(\gamma),\qquad
\Omega^{*}(-\gamma)=\Omega^{*}(\gamma).
\label{eq:parity}
\end{equation}
For a unique equilibrium branch, these relations imply that the signed curvature is an odd function of the lattice shear angle.
Our numerical results further show that the curvature retains the sign predicted by the local sign law over the parameter range examined [Fig.~\ref{fig:parity}]. 
Meanwhile, the centerline radius of the helical state,
\begin{equation}
R=\frac{\lvert\kappa\rvert}{\kappa^2+\Omega^2},
\label{eq:radius}
\end{equation}
is unchanged by shear reversal, $R(-\gamma)=R(\gamma)$. 
Thus, reversing the lattice shear reverses the signed curvature while preserving the helical radius.
Mirror-related lattices with identical scalar elastic moduli therefore generate equal-radius helices of opposite winding, providing a direct link between microscopic packing and enantiomeric supramolecular structures.
The predicted reversal of macroscopic handedness is consistent with experimental observations that L-peptides and their D-enantiomers self-assemble into structures of opposite handedness~\cite{Wang2017}.

\subsection{Loss of the tubular branch at zero shear}

At $\gamma=0$, the free energy recovers curvature-inversion symmetry and the wide-ribbon stationarity conditions force both $\kappa^{*}\to 0$ and $\Omega^{*}\to 0$, so that the helical-radius expression Eq.~\eqref{eq:radius} becomes singular ($0/0$). 
In this case, the centerline is straight and the helical radius is undefined. 
The singularity thus marks the \emph{disappearance of the tubular branch}, rather than the formation of a tube with vanishing radius.

\section{Tube closure and terminal size selection}
\label{sec:tubesize}

\subsection{Zero-mismatch locking and helical geometry}

As the ribbon widens, the mismatch-dependent terms in the free energy increase more rapidly than the local bending--torsion energy. 
In particular, the stretching contribution scales as $W^4\Delta^4$ in the reduced free energy functional. 
A wide open ribbon with finite $\Delta$ would therefore accumulate a diverging elastic penalty. 
The equilibrium branch instead approaches the zero-mismatch morphology,
\begin{equation}
\lim_{W\to\infty}\Delta^*(W)=\lim_{W\to\infty}\left[\kappa^*(W)\sin\gamma-\Omega^*(W)\cos\gamma\right]=0.
\label{eq:compat}
\end{equation}

For $\sin\gamma\cos\gamma\neq 0$, Eq.~\eqref{eq:compat} gives
\begin{equation}
\frac{\kappa^*}{\Omega^*}=\cot\gamma,\qquad\Omega^*=\kappa^*\tan\gamma.
\label{eq:zeromismatch-relation}
\end{equation}
The curvature and torsion of a helical centerline determine its pitch angle through
\begin{equation}
\tan\theta_{\mathrm{pitch}}=\frac{\Omega^*}{\kappa^*}.
\end{equation}
In the wide-ribbon limit, the zero-mismatch condition gives $\Omega^*/\kappa^*=\tan\gamma$.
With both angles defined within $(-\pi/2,\pi/2)$ and using a consistent winding convention, this yields
\begin{equation}
\theta_{\mathrm{pitch}}=\gamma.
\label{eq:thetalock}
\end{equation}
The relation is the classical developability condition for a helix whose ruling direction is fixed by the molecular packing. 
In our model, developability is approached through energetic relaxation: the stretching penalty increasingly suppresses deviations from $\Delta=0$ as the ribbon grows laterally.

\subsection{Finite-width conditions for tube closure}

The zero-mismatch condition describes asymptotic geometric compatibility but does not by itself guarantee tube closure at finite width.
Let $P(W)$ denote the axial advance of one helical turn on the finite-width equilibrium branch. 
An ideal single-layer closure is geometrically admissible when the ribbon width matches this axial advance,
\begin{equation}
W_{\mathrm{geom}}\simeq P(W_{\mathrm{geom}}).
\label{eq:geometric-closure}
\end{equation}
As the ribbon grows laterally, geometric frustration is progressively relieved, the pitch angle approaches the lattice shear angle, $\theta_{\mathrm{pitch}}\to\gamma$, and the radius approaches its limiting value, $R\to R^*$.
Using these limiting values, the geometric closure condition becomes
\begin{equation}
W_{\mathrm{geom}}^{(\infty)}=P^*=2\pi R^*\lvert\tan\gamma\rvert.
\label{eq:ideal-closure}
\end{equation}

Geometric edge matching is necessary for ideal single-layer closure. 
At a geometrically admissible width, closure is thermodynamically favored if the bulk free-energy gain compensates for the excess free energy of joining the edges:
\begin{equation}
F_{\mathrm{open}}(W)- F_{\mathrm{tube}}(W)\geq F_{\mathrm{seam}}.
\label{eq:closure}
\end{equation}
Here $F_{\mathrm{open}}$ and $F_{\mathrm{tube}}$ denote the bulk free energies of the open and closed states, with $F_{\mathrm{seam}}$ accounting for the excess associated with edge joining. 
The actual closure width is therefore determined by the intersection of the geometric condition in Eq.~\eqref{eq:geometric-closure} and the
energetic condition in Eq.~\eqref{eq:closure}. 
Defects, edge registry, seam elasticity, and kinetic rearrangement can shift the observed closure point away from the ideal value $W_{\mathrm{geom}}^{(\infty)}$. 
If $W$ is substantially smaller than the helical pitch, the ribbon remains open; if it exceeds the single-layer matching width, overlap or multilayer closure may occur, providing a possible route to multi-walled tubes~\cite{Gobeaux2013}.

\subsection{Terminal radius and pitch in the infinite-width limit}

When geometric mismatch approaches zero and the zero-strain approximation applies, the reduced free energy yields a simple analytical expression for the terminal tube radius.
Under $\Delta=0$, the nonlocal dispersion and stretching terms vanish to leading order, and the remaining local energy is
\begin{equation}
\free_{\mathrm{local}}=(\Omega-1)^2+\nu\kappa^2.
\end{equation}
Substituting $\Omega=\kappa\tan\gamma$ and minimizing with respect to
$\kappa$ gives
\begin{equation}
\kappa^*=\frac{\sin\gamma\cos\gamma}{\nu\cos^2\gamma+\sin^2\gamma},
\qquad
\Omega^*=\frac{\sin^2\gamma}{\nu\cos^2\gamma+\sin^2\gamma}.
\label{eq:lockedkappa}
\end{equation}
Restoring dimensions through $\kappa_{\mathrm{dim}}=\Omega_0\kappa^*$ and $\Omega_{\mathrm{dim}}=\Omega_0\Omega^*$, the nonnegative centerline radius is
\begin{equation}
R^*=\frac{\nu\cos^2\gamma+\sin^2\gamma}{\Omega_0\lvert\tan\gamma\rvert},
\label{eq:Rstar}
\end{equation}
and the corresponding pitch magnitude is
\begin{equation}
P^*=\frac{2\pi}{\Omega_0}\left(\nu\cos^2\gamma+\sin^2\gamma\right).
\label{eq:Pstar}
\end{equation}
These expressions apply for $0<\lvert\gamma\rvert<90^\circ$. 
The limit $\gamma\to0$ is singular because the tubular branch disappears, rather than producing a tube of infinite radius.

For fixed $\Omega_0$, $\nu$, and $\lvert\gamma\rvert$, our model gives a characteristic terminal diameter $D^*=2R^*$ and pitch $P^*$ in equilibrium. 
These values provide a reference for comparison with the characteristic diameters measured in peptide nanotube systems,  including lanreotide-derived and bolaform hexapeptides nanotubes~\cite{Valery2003,Tarabout2011,Zhao2018}. 
Finite-width effects, multilayer formation, defects, and the kinetics of edge joining may shift the observed diameter or closure width.

\section{Inverse identification of microscopic parameters from morphology}

\subsection{Inverse formulation}

To infer microscopic packing and elastic parameters from measured morphology, we jointly analyze the width-dependent radius $R(W)$ and pitch $P(W)$.
For each measured width, minimization of Eq.~\eqref{eq:freduced} at the corresponding reduced width yields the equilibrium reduced curvature and torsion, $(\kappa^*,\Omega^*)$.
The dimensional observables are then calculated as $R(W)=\lvert\kappa^{*}\rvert/\big(\kappa^{*2}+\Omega^{*2}\big)$ and $P(W)=2\pi\Omega^{*}/\big(\kappa^{*2}+\Omega^{*2}\big)$ (dimensional via $\Oh^{-1}$), where $\boldsymbol{\vartheta}=(\Omega_0,\nu,\gamma,\beta)$.
A single terminal diameter constrains only a combination of $\Omega_0$, $\nu$, and $\gamma$, rather than determining each parameter separately.
By contrast, measurements across multiple widths capture how curvature and torsion evolve during lateral growth, providing additional constraints that help distinguish the contributions of individual parameters.
These parameters are estimated by minimizing the weighted residual
\begin{equation}
\begin{split}
\chi^2(\bm{\vartheta})=\sum_i\bigg[\frac{R_{\mathrm{model}}(W_i;\bm{\vartheta})-R_i}{\sigma_{R,i}}\bigg]^2\\+\sum_i\bigg[\frac{P_{\mathrm{model}}(W_i;\bm{\vartheta})-P_i}{\sigma_{P,i}}\bigg]^2,
\end{split}
\label{eq:chi2}
\end{equation}
subject to positive elastic moduli and the physically admissible range of $\gamma$.
Here, $R_i$ and $P_i$ are the radius and pitch measured at width $W_i$, and $\sigma_{R,i}$ and $\sigma_{P,i}$ are their respective weighting scales, which set the weights in the optimization.

\subsection{Width-resolved morphology: joint inversion of radius and pitch}

We fit the width-dependent radius and pitch reported by Zhang \emph{et al.}~\cite{Zhang2019} using the constrained residual in Eq.~\eqref{eq:chi2}. 
The joint inversion gives
\begin{equation}
\begin{gathered}
\Oh=0.0214~\mathrm{nm}^{-1},\qquad\nu=2.60,\\
\gamma=54.2^\circ,\qquad\beta=0.036,
\end{gathered}
\label{eq:zhangparams}
\end{equation}
The fitted curves reproduce the overall increase of the radius and the nonmonotonic evolution of the pitch. 
Considering the geometric locking relation discussed in [Sec.~\ref{sec:tubesize}],  $\theta_{\mathrm{pitch}}\simeq\gamma$, the microscopic shear angle can be estimated from the macroscopic pitch angle.
The inferred $\Omega_0$ and $\gamma$ are broadly consistent with estimates of $\Omega_0\approx0.03~\mathrm{nm}^{-1}$ and $\theta_{\mathrm{pitch}}\approx64^\circ$ reported by Zhang's work~\cite{Zhang2019}.
The remaining differences are understandable: the reported $P(W)$ and $R(W)$ are statistical averages subject to experimental uncertainty and sample-to-sample variation, and the observed ribbons may not have fully relaxed to the equilibrium configurations assumed by the model.
They may instead be transient or metastable states.

\begin{figure*}[t]
\includegraphics[width=0.9\textwidth]{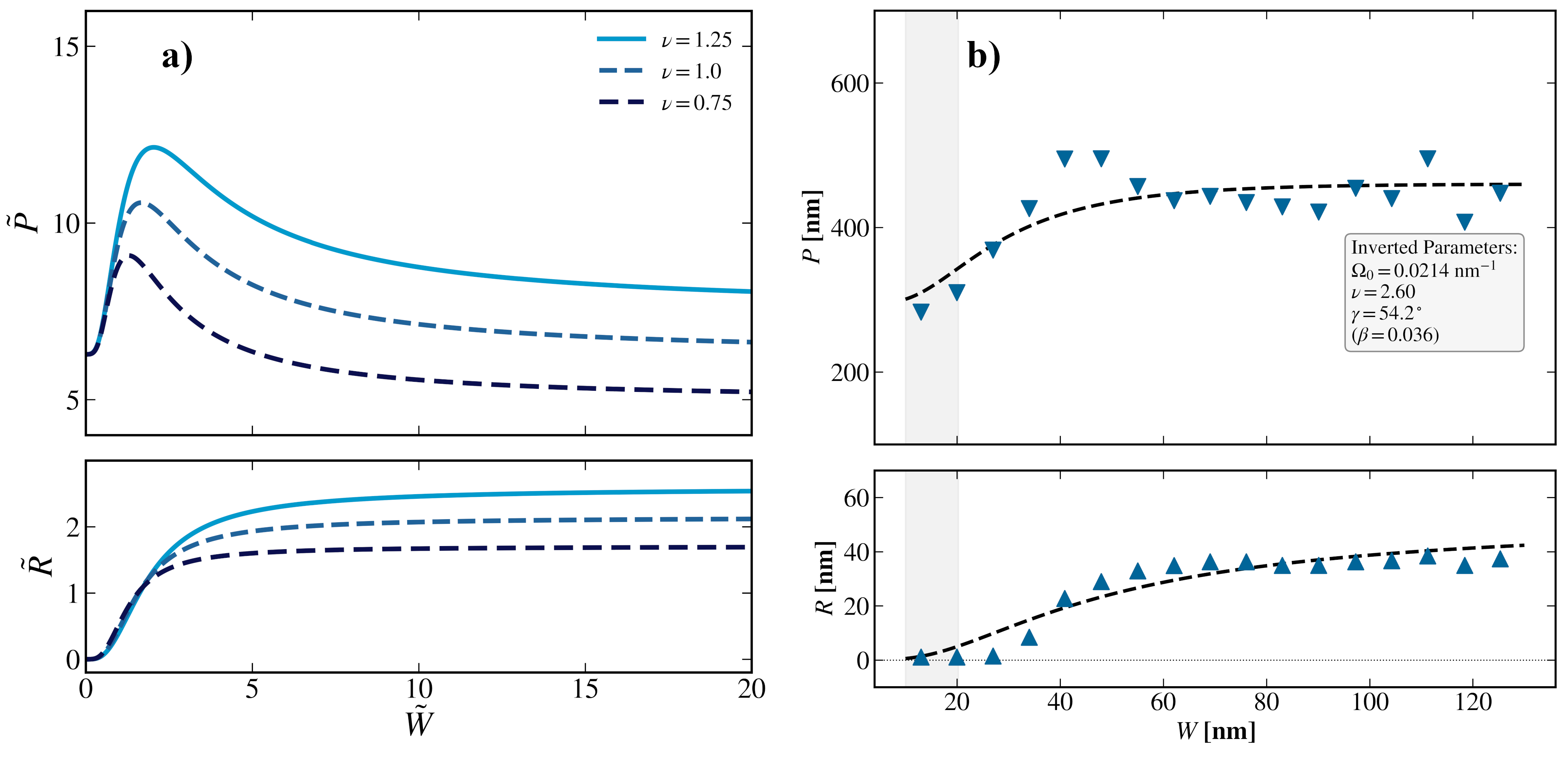}
\caption{Pitch overshoot and joint inversion of width-resolved data. Left panels: model predictions for the reduced pitch $\widetilde{P}=\Omega_0 P_{\mathrm{dim}}$ (top) and radius $\widetilde{R}=\Omega_0 R_{\mathrm{dim}}$ (bottom) as functions of $\widetilde{W}=W_{\mathrm{dim}}/W_{\rm c}$, where $\widetilde{W}$ is the same reduced width denoted by $W$ in Eq.~\eqref{eq:freduced}.
The pitch exhibits a transient overshoot near the twisted-to-helical transition. 
Right panels: comparison with the width-dependent measurements of Zhang \emph{et al.}~\cite{Zhang2019} for amphiphilic nanoribbons; the joint fit gives $\Oh=0.0214~\mathrm{nm}^{-1}$, $\nu=2.60$, $\gamma=54.2^\circ$, and $\beta=0.036$.}
\label{fig:zhangfit}
\end{figure*}

A notable prediction of the model is a pitch overshoot arising from the competition between torsional relaxation and width-dependent geometric frustration.
Its occurrence and magnitude depend on the model parameters: although the fitted curves for the data in Ref.~\cite{Zhang2019} show no pronounced overshoot, other physically admissible parameter sets produce a clear overshoot, as illustrated in [Fig.~\ref{fig:zhangfit}(a)].
Applying the same dimensionless inversion to the macroscopic strips of Armon \emph{et al.}~\cite{Armon2011} gives $\Wc=1.93$, $P_0=7.18$, $\nu=1.49$, and $\gamma=27.2^\circ$.
In this case, the fitted pitch exhibits a pronounced overshoot [Supplemental Material Fig. S1], providing experimental support for this predicted behavior.
The agreement across molecular nanoribbons and macroscopic strips supports the multiscale applicability of the theoretical framework. 
The fitting data for the nanoribbons~\cite{Zhang2019} and the elastic strips~\cite{Armon2011} were digitized from the published figures. The source panels and digitization procedure are included in [Supplemental Material Sec. S1].

\subsection{Terminal diameters under a single control variable}

\begin{figure*}[t]
\includegraphics[width=0.9\textwidth]{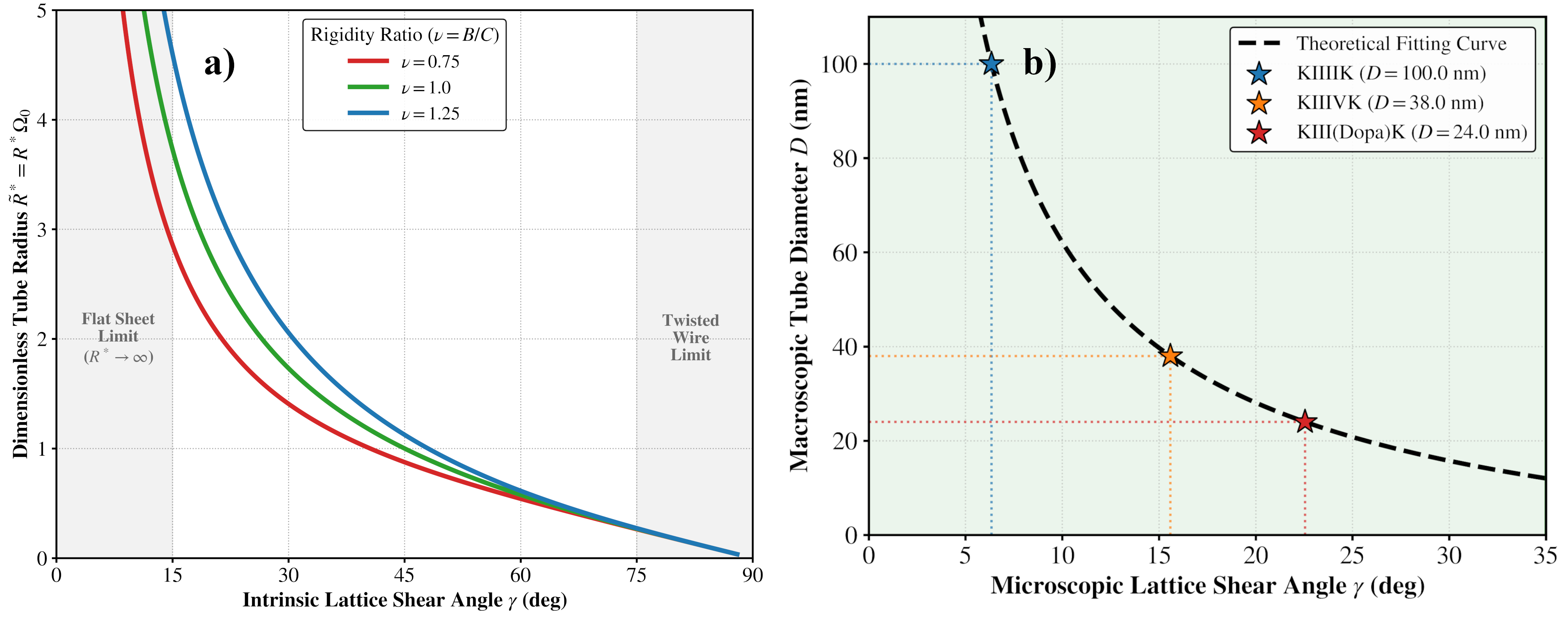}
\caption{Theoretical curve for the selected terminal tube radius. Left: dimensionless tube radius $R^{*}\Oh$ versus intrinsic lattice shear angle $\gamma$ from Eq.~\eqref{eq:Rstar} for several modulus ratios $\nu=B/C$, showing the flat-sheet limit ($R^{*}\to\infty$ as $\gamma\to 0$) and the twisted-wire limit. Right: normalized theoretical curve with the measured diameters of the closely related peptide series KIIIIK ($100$~nm), KIIIVK ($38$~nm), and KIII(Dopa)K ($24$~nm)~\cite{Zhao2018}, consistent with $\nu=4.2$ and a monotonic increase of the inferred lattice shear angle from $6.3^\circ$  to $15.6^\circ$ and $25.2^\circ$.}
\label{fig:master}
\end{figure*}

When only terminal tube diameters are available, parameter inference remains possible for closely related peptide variants that differ by a small modification to a single side chain.
Assuming that the modification leaves the hydrogen-bonding and lateral interaction strengths approximately unchanged, we treat $\Omega_0$ and $\nu$ as shared parameters.
The zero-mismatch expression in [Eq~\eqref{eq:Rstar}] then gives
\begin{equation}
\frac{D_i}{D_j}=\frac{\big(\nu\cos^2\gamma_i+\sin^2\gamma_i\big)\,\lvert\tan\gamma_j\rvert} {\big(\nu\cos^2\gamma_j+\sin^2\gamma_j\big)\,\lvert\tan\gamma_i\rvert},
\label{eq:Dratio}
\end{equation}
Under these assumptions, differences in terminal diameter can be used to estimate how side-chain substitution changes the lattice shear angle.
Zhao \emph{et al.}~\cite{Zhao2021,Zhao2018} reported a suitable series: KIIIIK, KIIIVK, and KIII(Dopa)K, which differ at a single residue and form nanotubes with characteristic diameters of approximately 100, 38, and 24 nm, respectively. 
Our previous molecular simulation study supplies a prior intrinsic twist density $\Oh\approx 0.75~\mathrm{nm}^{-1}$ (a twist of roughly $0.3$~rad over the $0.4$~nm intermolecular spacing~\cite{Deng2021}), and a broad prior $0.1\lesssim\nu\lesssim 10$ is used for the modulus ratio. 
The diameter data collapse onto the theoretical curve for $\nu=4.2>1$, with the effective shear angle increasing monotonically from only  $6.3^\circ$ (largest tube) to ${\approx}15$--$25^\circ$ (smallest tube) [Fig.~\ref{fig:master}]. 
The nonlinear $1/\tan\gamma$ factor in Eq.~\eqref{eq:Rstar} explains why a modest side-chain-induced registry shift produces an approximately fivefold change in macroscopic diameter.

Taken together, the two inversion strategies establish the broader significance of the theory: experimentally accessible macroscopic morphologies become quantitative probes of otherwise inaccessible microscopic packing structures and intermolecular interactions. 

\section{Testable predictions}
\label{sec:predictions}

Beyond reproducing the published data above, the framework makes four quantitative, falsifiable predictions that involve no fitting beyond the four physical parameters and are within reach of existing experimental platforms. 
(P1)~\emph{Sign law.} Mirror-image peptide sequences must produce equal-diameter, opposite-handed tubes; moreover, as the lattice shear is continuously tuned through zero, the theory predicts the disappearance of the tubular branch---the tube disappears rather than shrinking continuously---which is the sharp, discriminating signature of Eq.~\eqref{eq:signlaw}. 
(P2)~\emph{Pitch-angle locking.} The measured helical pitch angle $\theta_{\mathrm{pitch}}$ must equal the lattice shear angle $\gamma$ independent of the modulus ratio, so a pitch-angle measurement directly determines $\gamma$ without any molecular-resolution input, and an independently inferred $\gamma$ must match it. 
(P3)~\emph{Transient pitch overshoot.} In width- or time-resolved growth, the pitch must pass through a maximum before settling to $P^{*}$; this feature, already visible in the data of Ref.~\cite{Zhang2019}, should be reproduced systematically by cryo-TEM series and constitutes a distinct signature of the finite-width transition. 
(P4)~\emph{Diameter scaling.} For closely related peptide variants  such as KIIIIK, KIIIVK, and KIII(Dopa)K, the hydrogen-bonding and lateral interactions are assumed to remain approximately unchanged, allowing \(\nu\) and \(\Omega_0\) to be treated as shared parameters. 
Their terminal diameters are therefore expected to follow the theoretical curve of Eq.~\eqref{eq:Dratio}. 
Once these shared parameters are established, the diameter of a new variant can be predicted from an estimate of its lattice shear angle.
Collectively these predictions upgrade morphology from a descriptive outcome to a quantitative test of molecular packing and define the immediate experimental benchmark for the theory.

\section{Conclusions}

We have developed a unified geometric-compatibility theory that connects the packing geometry of discrete peptide building blocks to the global morphology of chiral supramolecular assemblies. 
By coarse-graining hydrogen-bonded tapes and their lateral side-chain interactions, we obtain an anisotropic Cosserat ribbon model.
Based on the model, we identify the lattice shear angle $\gamma$ as the key parameter coupling molecular twist to macroscopic bending through the geometric mismatch $\Delta=\kappa\sin\gamma-\Omega\cos\gamma$. 
The model further establishes that the local bending–torsion, nonlocal dispersion, and stretching contributions to the ribbon’s elastic energy scale as $W$, $W^3$, and $W^5$, respectively.
As the ribbon grows laterally, the more rapidly increasing nonlocal penalties amplify the energetic cost of geometric mismatch, driving the morphological transition.

The framework yields a unified, experimentally scrutinized answer to the three questions posed in the Introduction.
(i)~Orthogonal packing preserves curvature-inversion symmetry: widening suppresses torsion but never creates curvature, and the assembly approaches a flat sheet; a nonzero shear angle activates curvature and stabilizes the tubular branch. 
(ii)~Within an explicitly identified stability regime, the emerging handedness obeys the sign law $\operatorname{sgn}\kappa^{*}=\operatorname{sgn}(\sin 2\gamma)$, protected by the exact mirror symmetry $f(-\kappa,\Omega;-\gamma)=f(\kappa,\Omega;\gamma)$, so enantiomeric lattices produce equal-radius tubes of opposite handedness, and removing shear eliminates the tubular branch altogether. 
(iii)~As the ribbon grows laterally, the increasing stretching penalty drives the geometric mismatch toward zero, locking the macroscopic pitch angle to the microscopic shear angle, $\theta_{\mathrm{pitch}}=\gamma$.
Under this zero-mismatch approximation, the theory yields analytical expressions for the radius and pitch Eqs.~\eqref{eq:Pstar} and~\eqref{eq:Rstar}, showing how intrinsic packing and elastic parameters set a characteristic terminal diameter. 
The predicted pitch overshoot provides an additional measurable signature of the width-dependent transition, while the inverse formulation enables molecular packing parameters to be inferred from macroscopic morphology.
Fits to nanoribbon, macroscopic strip, and peptide nanotube data support the framework across widely separated length scales.
This agreement suggests that the geometric coupling between microscopic packing and macroscopic morphology extends beyond peptide assemblies.
The same framework may therefore help explain chirality and size selection in other anisotropic systems, including amphiphilic, peptidomimetic, and nematic-elastomer assemblies.

Matching the ribbon width to the helical pitch provides a geometric estimate of the closure width, while the precise closure point also depends on edge alignment, the free energy of joining the ribbon edges, defects, and kinetic rearrangements.
Quantifying these energetic contributions, together with sequence-specific molecular calculations of $(\Omega_0,\nu,\gamma)$, would enable more precise predictions of tube diameter and closure width for specific peptide systems.
The present framework nevertheless provides a tractable route for predicting morphology from molecular packing and inferring microscopic parameters from measured structures.
It offers testable predictions [Sec.~\ref{sec:predictions}] and design principles for controlling the topology, handedness, and dimensions of supramolecular nanotubes.

\begin{acknowledgments}
We thank Professor Hao Wu for valuable discussions.
We also thank the broader research community whose published experimental data provided the basis for the comparisons presented here. 
This work is partially supported by the National Natural Science Foundation of China (Nos. 12574236, 12447101).

During the preparation of this manuscript, the authors used Gemini, ChatGPT and CodeBuddy (powered by GLM) to assist with manuscript organization and the development and debugging of data-analysis code. 
All AI-assisted outputs were critically reviewed, tested, and revised by the authors, who take full responsibility for the scientific content, analyses, and conclusions of this work.
\end{acknowledgments}

\section*{Code availability}

The Python scripts used for the numerical calculations, parameter fitting, and figure generation are available at \url{https://github.com/dengli33-ret/PeptideAssemblyModel}.
The digitized datasets used for fitting are embedded in the corresponding scripts.

\appendix

\section{Local curvature and torsion of off-center material lines}
\label{app:curvature}

For a material line at transverse offset $w$, $\mathbf{R}(s,w)=\mathbf{r}_0(s)+w\,\mathbf{u}(s)$ with $q\equiv w\Delta$ and the locally uniform (osculating) approximation $\Delta'=\kappa'=\Omega'=0$, one has $\mathbf{R}'=\mathbf{t}+q\mathbf{n}$ and $\mathbf{R}''=-q\kappa\,\mathbf{t}+\kappa\,\mathbf{n}+q\Omega\,\mathbf{b}$. 
The stretch ratio is $\lambda(w)=\sqrt{1+q^2}$, giving the exact axial strain $\epsilon_w=\sqrt{1+w^2\Delta^2}-1\simeq\tfrac{1}{2}w^2\Delta^2$. 
The exact curvature and torsion of the material line are
\begin{equation}
\kappa^2(w)=\frac{\kappa^2+q^2\big(\kappa^2+\Omega^2\big)}{\big(1+q^2\big)^2},
\qquad
\Omega(w)=\frac{\Omega}{1+q^2},
\label{eq:exactkt}
\end{equation}
whose small-offset expansions, $\kappa^2(w)=\kappa^2+w^2\Delta^2(\Omega^2-\kappa^2)+\mathcal{O}(w^4\Delta^4)$ and $(\Omega(w)-\Oh)^2=(\Omega-\Oh)^2-2w^2\Delta^2\,\Omega(\Omega-\Oh)+\mathcal{O}(w^4)$, lead to Eqs.~\eqref{eq:strain_expansion}--\eqref{eq:torsion_expansion}. 
At $\kappa=0$, the torsion is interpreted through the material frame, with $\Omega(w=0)=\Omega$.
Expanding the exact expressions and integrating the resulting elastic energy across the width recovers Eqs.~\eqref{eq:F_W1}--\eqref{eq:full_W5} to the retained order.

\section{Reduced functional: derivation details}
\label{app:nondim}

Dividing each contribution of Eq.~\eqref{eq:effective_free_energy} by $F_0=\tfrac{1}{2}CW\Oh^2$ and using $\Wc^4=C/(Y\Oh^2)$ gives term by term: (i) $\free_{\mathrm{local}}=(\Omega-1)^2+\nu\kappa^2$, with the width canceling exactly; (ii) $\free_{\mathrm{disp}}=\beta W^2\Delta^2\,\Phi$ with $\beta=\Oh^2\Wc^2/6$, the factor $1/6$ arising from the width moment $\int_{-W/2}^{W/2}w^2\,dw=W^3/12$ combined with the normalization factor $1/2$ in $F_0$; and (iii) $\free_{\mathrm{stretch}}=2W^4\Delta^4$, whose numerical coefficient is fixed by the choice of $F_0$ and is not adjustable.
Although $F_0$ depends on $W$, it is positive and independent of the state variables $\kappa$ and $\Omega$.
Normalization by $F_0$ therefore leaves the equilibrium solutions unchanged at each fixed width.

\bibliographystyle{unsrt}
\bibliography{pep-refs}

\end{document}